\documentclass[conference]{IEEEtran}
\IEEEoverridecommandlockouts
\usepackage{newtxtext}
\usepackage{amsmath,amssymb}
\usepackage{graphicx}
\usepackage{booktabs}
\usepackage{xcolor}
\usepackage{cite}
\usepackage{multirow}
\usepackage{eso-pic}

\newcommand{\SAK}{0.772}
\newcommand{\PAK}{0.783}
\newcommand{\SEK}{0.821}
\newcommand{\PEK}{0.820}
\newcommand{\SCK}{0.803}
\newcommand{\PCK}{0.809}
\newcommand{\SDK}{0.840}
\newcommand{\PDK}{0.839}
\newcommand{\pvK}{$<$~0.001}

\newcommand{\nDK}{10}
\newcommand{\SAC}{0.860}
\newcommand{\PAC}{0.873}
\newcommand{\SEC}{0.864}
\newcommand{\PEC}{0.878}
\newcommand{\SCC}{0.875}
\newcommand{\PCC}{0.886}
\newcommand{\SDC}{0.881}
\newcommand{\PDC}{0.893}
\newcommand{\pvC}{0.014}

\newcommand{\nDC}{10}
\newcommand{\SAL}{0.777}
\newcommand{\PAL}{0.816}
\newcommand{\SEL}{0.749}
\newcommand{\PEL}{0.772}
\newcommand{\SCL}{0.807}
\newcommand{\PCL}{0.842}
\newcommand{\SDL}{0.805}
\newcommand{\PDL}{0.836}
\newcommand{\pvL}{0.021}

\newcommand{\nDL}{10}
\newcommand{\SAV}{0.708}
\newcommand{\PAV}{0.765}
\newcommand{\SEV}{0.769}
\newcommand{\PEV}{0.793}
\newcommand{\SCV}{0.752}
\newcommand{\PCV}{0.791}
\newcommand{\SDV}{0.751}
\newcommand{\PDV}{0.795}
\newcommand{\pvV}{$<$~0.001}

\newcommand{\nDV}{10}
\newcommand{\MA}{0.781}

\newcommand{\MC}{0.805}

\newcommand{\ME}{0.805}

\newcommand{\MD}{0.818}

\newcommand{\aDAK}{0.067}
\newcommand{\aDCK}{0.037}
\newcommand{\aDAC}{0.021}
\newcommand{\aDCC}{0.006}
\newcommand{\aDAL}{0.027}
\newcommand{\aDCL}{0.002}
\newcommand{\aDAV}{0.043}

\newif\ifincK\newif\ifincC\newif\ifincL\newif\ifincV\newif\ifdraftall
\newcount\ndb\newcount\nsm\newcount\dbi\newcount\colidx
\incKtrue\incCtrue\incLtrue\incVtrue\ndb=4 \nsm=3
\newif\ifDall\newif\ifDeq
\ifnum\numexpr\nDK+\nDC+\nDL+\nDV\relax=40 \Dalltrue\fi
\ifnum\nDK=\nDC\relax\ifnum\nDC=\nDL\relax\ifnum\nDL=\nDV\relax\Deqtrue\fi\fi\fi
\newcommand{\nword}[1]{\ifcase#1 zero\or one\or two\or three\or four\fi}
\newcommand{\lsep}[1]{\global\advance\dbi1 \ifnum\dbi<#1\relax\ifnum\numexpr#1-\dbi\relax=1 \ifnum#1=2\relax\space and\space\else, and\space\fi\else,\space\fi\fi}
\newcommand{\dbl}[4]{\global\dbi=0 \ifincK#1\lsep\ndb\fi\ifincC#2\lsep\ndb\fi\ifincL#3\lsep\ndb\fi\ifincV#4\lsep\ndb\fi}

\def\pfx#1#2\pfxstop{\ifx$#1$p$~#1#2\else$p$~=~#1#2\fi}
\newcommand{\pv}[1]{\expandafter\pfx#1\pfxstop}
\ifincK\def\cK#1#2{&#1&#2}\else\def\cK#1#2{}\fi
\ifincC\def\cC#1#2{&#1&#2}\else\def\cC#1#2{}\fi
\ifincL\def\cL#1#2{&#1&#2}\else\def\cL#1#2{}\fi
\ifincV\def\cV#1#2{&#1&#2}\else\def\cV#1#2{}\fi
\def\dbhead{}\def\dbrule{}\colidx=2
\newcommand{\addhead}[1]{\advance\colidx1 \edef\dbhead{\unexpanded\expandafter{\dbhead}&\noexpand\multicolumn{2}{c}{#1}}\edef\dbrule{\unexpanded\expandafter{\dbrule}\noexpand\cmidrule(lr){\the\colidx-\the\numexpr\colidx+1\relax}}\advance\colidx1 }
\ifincK\addhead{KoNViD-1k}\fi\ifincC\addhead{CVD2014}\fi\ifincL\addhead{LIVE-Qualcomm}\fi\ifincV\addhead{LIVE-VQC}\fi
\providecommand{\DN}[1]{#1}
\newcommand{\XXval}{XX}
\ifx\MD\XXval\def\MDrow{}\else\def\MDrow{Proposed (D, $n=9$) & 85.0\,G, 47.0\,M & \SDK & 4.4\,G, 5.9\,M & \MD \\}\fi
\newcommand{\bmax}[4]{\ifdim#1pt<#2pt #1\else\ifdim#1pt<#3pt #1\else\ifdim#1pt<#4pt #1\else\textbf{#1}\fi\fi\fi}

\begin{document}

\title{Lightweight No-Reference Video Quality Assessment for Consumer Devices With Dual Heterogeneously Pre-Trained CNNs and Trainable-Range Control\thanks{This work was supported by Institute of Information \& communications Technology Planning \& Evaluation (IITP) grant funded by the Korea government (MSIT) (No.~RS-2024-00398157, Development of AI-Native 6G Systems Orchestrating AI-Native Services). $^{*}$Corresponding author: Sojung Lee.}}

\author{\IEEEauthorblockN{Sungman Hong, Yujeong Sim, Jinsoo Jeong, and Sojung Lee$^{*}$}
\IEEEauthorblockA{AI Development Team, LIG Accuver\\
Republic of Korea\\
\{sungman.hong, yujeong.sim, jinsoo.jeong, sojung.lee\}@ligaccuver.com}
}

\maketitle
\AddToShipoutPictureBG*{\AtPageLowerLeft{\raisebox{6mm}{\makebox[\paperwidth]{\parbox{0.86\paperwidth}{\centering\scriptsize \copyright~2027 IEEE. Personal use of this material is permitted. Permission from IEEE must be obtained for all other uses, in any current or future media, including reprinting/republishing this material for advertising or promotional purposes, creating new collective works, for resale or redistribution to servers or lists, or reuse of any copyrighted component of this work in other works. Accepted to IEEE ICCE 2027.}}}}}

\begin{abstract}
Estimating perceived video quality on the device lets smartphones and streaming devices manage the quality of experience (QoE) without uploading user video. Such no-reference video quality assessment (NR-VQA) must be accurate on in-the-wild content and still fit a consumer-device budget. Convolutional neural networks (CNNs) suit this budget, as they are generally lighter than vision transformers and benefit from active research on mobile architectures, but lightweight CNN-based NR-VQA models keep an ImageNet-pre-trained CNN frozen because rated video databases contain at most about a thousand videos, so their features describe content rather than distortion. We improve such models at the feature extraction stage alone and leave the temporal module unchanged. Two CNNs can be pre-trained on any two databases, in this paper ImageNet-1k for classification and KonIQ-10k for image quality regression, to extract complementary features, and a trainable-range control fine-tunes only the last layers of each CNN on video frames, separately from the temporal module, and adopts them only when they improve the validation performance. The adaptation thus adds no inference cost and falls back to the frozen CNNs when it does not help. On KoNViD-1k, CVD2014, LIVE-Qualcomm, and LIVE-VQC, the model raises the Spearman correlation of the VSFA baseline from \SAK, \SAC, \SAL, and \SAV\ to \SDK, \SDC, \SDL, and \SDV, respectively. \DN{Built on MobileNetV3, the dual design raises the SROCC on KoNViD-1k from 0.781 to 0.818} while requiring 4.4~GMACs per 960$\times$540 frame, about one-tenth of a single ResNet-50.
\end{abstract}


\section{Introduction}
Video dominates mobile Internet traffic~\cite{iceic24}, and its perceived quality largely determines the quality of experience (QoE) of consumers. Consumer devices therefore increasingly estimate perceptual quality on the device itself: a smartphone camera can flag a shaky or underexposed clip while it can still be recaptured, a gallery can rank clips for sharing, and a streaming client can adapt to perceived rather than nominal quality. No pristine reference is available in these cases, and processing on the device keeps user video private and avoids network latency. The no-reference video quality assessment (NR-VQA) model must therefore meet three requirements at once: accuracy on diverse in-the-wild content, a computational cost that fits a consumer device, and training from the small subjectively rated databases that exist.

Current NR-VQA models trade these requirements against each other. End-to-end models with video transformer backbones~\cite{fastvqa,dover} reach the highest accuracy, but they are trained on LSVQ, a database of about 39,000 videos~\cite{patchvq}, and their backbones are heavy for a consumer device. CNNs, in contrast, are generally lighter than vision transformers and remain the de facto choice for mobile vision tasks~\cite{mobilevit}, with active research on mobile architectures such as MobileNetV3~\cite{mobilenetv3}. Lightweight NR-VQA models in the line of VSFA~\cite{vsfa,mdtvsfa} therefore extract frame features with a CNN pre-trained on ImageNet~\cite{imagenet}, model their temporal dependence with a gated recurrent unit, and pool the frame scores with a temporal hysteresis model. Because subjectively rated video databases contain only 208 to 1,200 videos~\cite{konvid,cvd,liveq,livevqc}, these models keep the CNN frozen, which leaves two limitations: the features are shaped by a single source task that emphasizes object categories rather than distortions, and they never receive quality supervision. Fine-tuning the CNN is the obvious remedy, but with a few hundred training videos the fine-tuned CNN can overfit and fall below the frozen one it started from.

This paper improves the lightweight CNN design at the feature extraction stage alone. The temporal module of VSFA is kept unchanged, so every gain comes from better frame features and the method applies wherever such a model is deployed. Our contributions are threefold. (i)~\emph{Dual heterogeneous pre-training}: two CNNs can be pre-trained on any two different databases, Database-1 and Database-2, preferably ones that supply complementary features (Section~\ref{sec:dual}); here they are ImageNet-1k and KonIQ-10k~\cite{koniq}. (ii)~\emph{Trainable-range control with validation-guarded adoption}: the standard partial fine-tuning of the last $n$ layers~\cite{yosinski} is applied to each CNN with $n$ as an explicit design variable; the fine-tuning is separated from the temporal module, changes no architecture, and is adopted only when it raises the validation performance, so it adds no inference cost (Sections~\ref{sec:range} and~\ref{sec:adopt}). (iii)~\emph{Evaluation for consumer devices}: ten splits on each of four in-the-wild databases, which show that the benefit of fine-tuning depends on the database, and a MobileNetV3 instantiation whose dual backbone costs about one-tenth of a single ResNet-50 (Section~\ref{sec:exp}).

\section{Related Work}
\emph{CNN-based NR-VQA.} VSFA~\cite{vsfa} and its mixed-database extension~\cite{mdtvsfa} combine frozen ImageNet features with a recurrent temporal model and remain a common choice when computation is limited. \emph{Quality-aware transfer.} Later models transfer quality-aware features learned on image or large video quality data~\cite{patchvq,bvqa} or train the backbone end to end~\cite{simplevqa,fastvqa,dover}; the strongest of them are trained on LSVQ and add 3D CNN or video transformer components whose cost exceeds a mobile budget. In this paper, CNN-2 transfers quality awareness from an image database instead, which requires no large video database and keeps the backbone a pair of 2D CNNs. \emph{Multiple pre-trained models.} PTM-VQA~\cite{ptmvqa} extracts features from several models pre-trained on different tasks, keeps their weights frozen, and integrates the features under an intra-consistency and inter-divisibility loss. We follow this direction within a consumer-device budget: two CNNs of the same lightweight architecture, pre-trained on two different databases, whose later layers are adapted to video frames rather than kept frozen. \emph{Partial fine-tuning.} Adapting only the later layers is a standard way to transfer a pre-trained CNN to a small target task~\cite{yosinski}, but how many layers to adapt, and whether adaptation helps at all, has received little attention in NR-VQA on small databases. We treat the trainable range as an explicit design variable and guard its adoption on validation data.

\begin{table*}[t]
\centering
\caption{\DN{Test} SROCC and PLCC (mean over \ifDall ten splits\else the splits; ten for A, E, and C\ifDeq\ and \nDK\ for D\else; for D, \nDK, \nDC, \nDL, and \nDV\ on KoNViD-1k, CVD2014, LIVE-Qualcomm, and LIVE-VQC\fi\fi). Rows with a reference report the values published in~\cite{vsfa}; VSFA$^\dagger$ is VSFA re-trained by us. All other rows share the temporal module of VSFA and the same frames and splits. Bold: best among A, E, C, and D.}
\label{tab:main}
\setlength{\tabcolsep}{3.4pt}
\begin{tabular}{lc*{\numexpr2*\ndb\relax}{c}}
\toprule
&\dbhead\\
\dbrule
Model & CNN pre-training\cK{SROCC}{PLCC}\cC{SROCC}{PLCC}\cL{SROCC}{PLCC}\cV{SROCC}{PLCC}\\
\midrule
BRISQUE~\cite{vsfa} & --\cK{0.654}{0.626}\cC{0.709}{0.715}\cL{0.504}{0.516}\cV{--}{--}\\
V-BLIINDS~\cite{vsfa} & --\cK{0.695}{0.658}\cC{0.746}{0.753}\cL{0.566}{0.568}\cV{--}{--}\\
VSFA~\cite{vsfa} & ImageNet\cK{0.755}{0.744}\cC{0.880}{0.885}\cL{0.737}{0.732}\cV{--}{--}\\
\midrule
VSFA$^\dagger$ (A) & ImageNet\cK{\bmax{\SAK}{\SEK}{\SCK}{\SDK}}{\bmax{\PAK}{\PEK}{\PCK}{\PDK}}\cC{\bmax{\SAC}{\SEC}{\SCC}{\SDC}}{\bmax{\PAC}{\PEC}{\PCC}{\PDC}}\cL{\bmax{\SAL}{\SEL}{\SCL}{\SDL}}{\bmax{\PAL}{\PEL}{\PCL}{\PDL}}\cV{\bmax{\SAV}{\SEV}{\SCV}{\SDV}}{\bmax{\PAV}{\PEV}{\PCV}{\PDV}}\\
Single KonIQ CNN (E) & KonIQ-10k\cK{\bmax{\SEK}{\SAK}{\SCK}{\SDK}}{\bmax{\PEK}{\PAK}{\PCK}{\PDK}}\cC{\bmax{\SEC}{\SAC}{\SCC}{\SDC}}{\bmax{\PEC}{\PAC}{\PCC}{\PDC}}\cL{\bmax{\SEL}{\SAL}{\SCL}{\SDL}}{\bmax{\PEL}{\PAL}{\PCL}{\PDL}}\cV{\bmax{\SEV}{\SAV}{\SCV}{\SDV}}{\bmax{\PEV}{\PAV}{\PCV}{\PDV}}\\
Dual, frozen (C) & ImageNet + KonIQ-10k\cK{\bmax{\SCK}{\SAK}{\SEK}{\SDK}}{\bmax{\PCK}{\PAK}{\PEK}{\PDK}}\cC{\bmax{\SCC}{\SAC}{\SEC}{\SDC}}{\bmax{\PCC}{\PAC}{\PEC}{\PDC}}\cL{\bmax{\SCL}{\SAL}{\SEL}{\SDL}}{\bmax{\PCL}{\PAL}{\PEL}{\PDL}}\cV{\bmax{\SCV}{\SAV}{\SEV}{\SDV}}{\bmax{\PCV}{\PAV}{\PEV}{\PDV}}\\
Proposed (D, \DN{$n=9$}) & ImageNet + KonIQ-10k\cK{\bmax{\SDK}{\SAK}{\SEK}{\SCK}}{\bmax{\PDK}{\PAK}{\PEK}{\PCK}}\cC{\bmax{\SDC}{\SAC}{\SEC}{\SCC}}{\bmax{\PDC}{\PAC}{\PEC}{\PCC}}\cL{\bmax{\SDL}{\SAL}{\SEL}{\SCL}}{\bmax{\PDL}{\PAL}{\PEL}{\PCL}}\cV{\bmax{\SDV}{\SAV}{\SEV}{\SCV}}{\bmax{\PDV}{\PAV}{\PEV}{\PCV}}\\
\bottomrule
\end{tabular}
\end{table*}
\section{Proposed Method}
\begin{figure}[t]
\centering
\includegraphics[width=0.94\columnwidth]{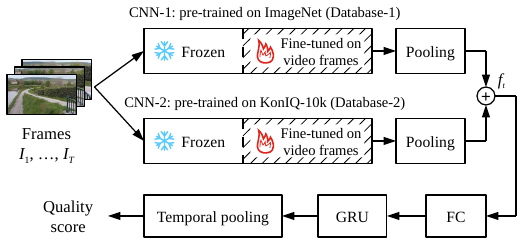}
\caption{Proposed model. Two CNNs of the same architecture, pre-trained on Database-1 and Database-2, extract complementary frame features. In each CNN, the trainable range $n$ moves the boundary (dashed line) between the frozen layers and the layers fine-tuned on video frames. The temporal module is that of VSFA~\cite{vsfa}. The CNNs and the temporal module are trained in separate steps on the video database (Section~\ref{sec:adopt}).}
\label{fig:arch}
\end{figure}
\subsection{Dual CNNs with Heterogeneous Pre-training}\label{sec:dual}
Each of the $T$ frames of a video is fed to two CNNs of the same architecture, CNN-1 and CNN-2, which are pre-trained on two different databases, Database-1 and Database-2 (Fig.~\ref{fig:arch}). Any two databases can be used. In this paper, Database-1 is ImageNet-1k and Database-2 is KonIQ-10k, because perceived quality depends both on what a frame shows and on how it is degraded~\cite{vsfa}. A CNN trained for image classification encodes the former, and a CNN trained for image quality regression the latter. CNN-1 keeps the ImageNet-1k classification weights. CNN-2 is fine-tuned for quality regression on the 7,058 training images of KonIQ-10k (L1 loss, 20 epochs) and reaches a test Spearman rank-order correlation coefficient (SROCC) of 0.919 with ResNet-50 and 0.880 with MobileNetV3-Large. Following~\cite{vsfa}, global average pooling (GAP) and global standard deviation pooling (GSP) of the last feature maps $M_t^{(i)}$ give the frame feature
\begin{equation}
f_t=\textstyle\bigoplus_{i=1,2}\big[\mathrm{GAP}(M_t^{(i)})\oplus\mathrm{GSP}(M_t^{(i)})\big],
\end{equation}
where $\oplus$ is concatenation. The two CNNs share no intermediate data and can be executed in parallel. The temporal module of VSFA (a fully connected layer, a gated recurrent unit, and subjectively inspired temporal pooling) maps $f_t$ to the video score; with a single ImageNet CNN and $n=0$, the model reduces to VSFA.

\subsection{Trainable-Range Control}\label{sec:range}
\begin{figure}[t]
\centering
\includegraphics[width=\columnwidth]{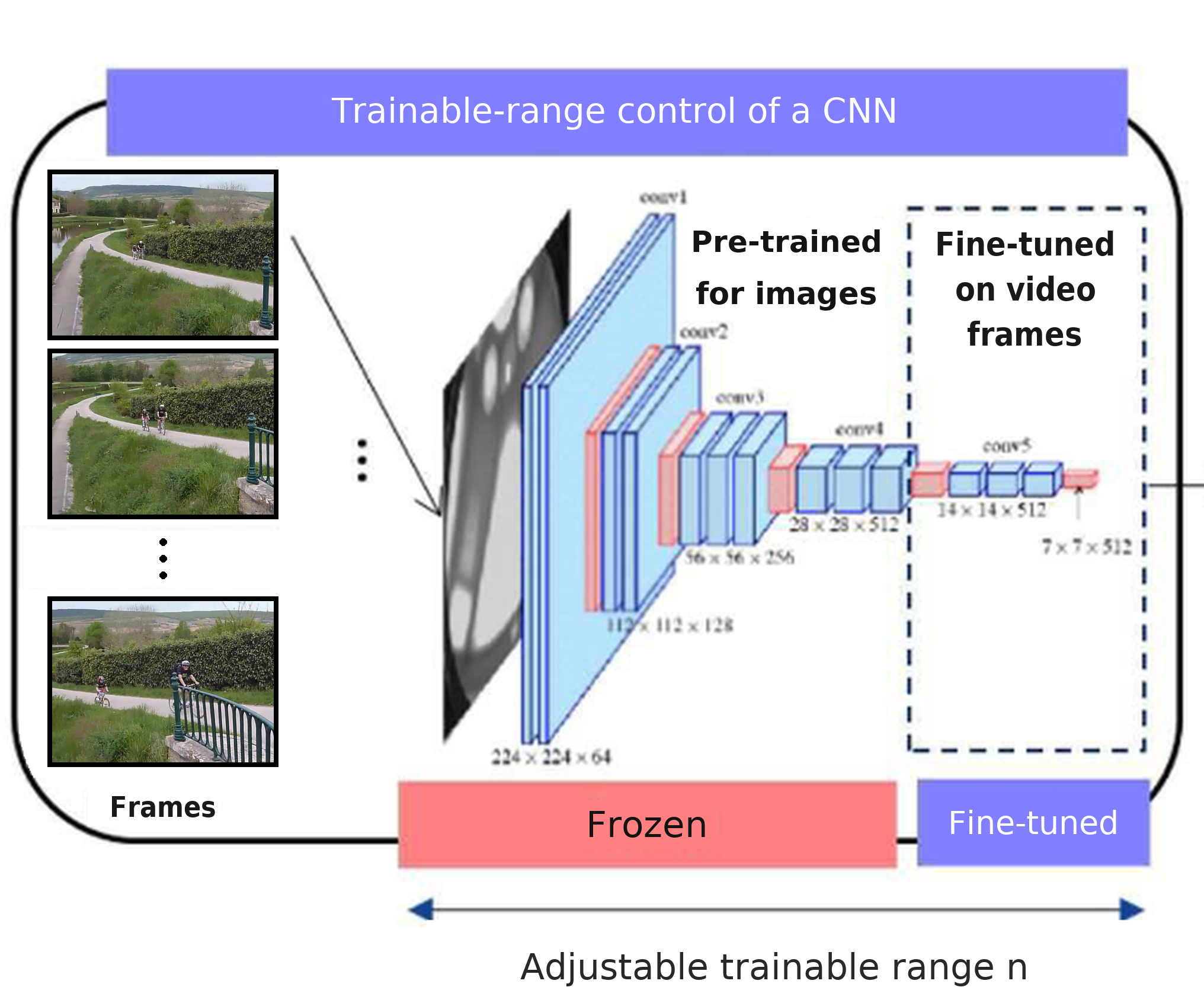}
\caption{Example of setting the trainable range in a CNN~\cite{patent}. The trainable range $n$ moves the boundary between the frozen layers, which keep the pre-trained image features, and the layers fine-tuned on video frames.}
\label{fig:range}
\end{figure}
Early CNN layers learn general features, whereas the later layers become specific to the source task~\cite{yosinski}. Adapting only the later layers therefore aligns the task-specific part of the features with quality while preserving the general early layers. Let $\theta_l$, $l=1,\dots,L$, denote the parameters of the convolution layers of a CNN from the input to the output. For a trainable range $n$, the trainable set is
\begin{equation}
\Theta(n)=\{\theta_l : l>L-n\},
\end{equation}
taken in whole residual (or inverted-residual) blocks; all other layers and all batch-normalization statistics stay frozen. The trainable range changes only weights, so the deployed model keeps the architecture and the inference cost of the frozen one. \DN{Here $n$ is a hyperparameter, and we set $n=9$ (Fig.~\ref{fig:range}).}

\begin{table}[t]
\centering
\caption{Backbone cost per 960$\times$540 frame and \DN{test} SROCC on \textup{KoNViD-1k}\protect\\\DN{(mean over the ten splits)}.}
\label{tab:light}
\setlength{\tabcolsep}{2.6pt}
\footnotesize
\begin{tabular}{lcccc}
\toprule
 & \multicolumn{2}{c}{ResNet-50} & \multicolumn{2}{c}{MobileNetV3-L} \\
\cmidrule(lr){2-3}\cmidrule(lr){4-5}
 & cost & SROCC & cost & SROCC \\
\midrule
ImageNet (A) & 42.5\,G, 23.5\,M & \SAK & 2.2\,G, 3.0\,M & \MA \\
KonIQ-10k (E) & 42.5\,G, 23.5\,M & \SEK & 2.2\,G, 3.0\,M & \ME \\
Dual (C) & 85.0\,G, 47.0\,M & \SCK & 4.4\,G, 5.9\,M & \MC \\
\MDrow
\bottomrule
\end{tabular}
\vspace{5pt}

{\footnotesize Cost: multiply-accumulate operations (G = $10^9$) and parameters (M = $10^6$) of the CNNs; the temporal module adds about 1\,M parameters.\\\DN{With $n=9$, D fine-tunes} conv5\_x of ResNet-50 (15.0\,M\DN{)} and the last two inverted-residual blocks and final 1$\times$1 convolution of MobileNetV3 (1.8\,M).}
\end{table}
\subsection{Decoupled Adaptation with Validation-Guarded Adoption}\label{sec:adopt}
Joint fine-tuning of the CNNs and the temporal module is fragile on small databases: the temporal module is fitted to the current features, and every update of the CNNs shifts them. We therefore never train the CNNs and the temporal module together: after the pre-training on Database-1 and Database-2, training on each video database proceeds in three steps. \emph{Step~1 (temporal module, frozen CNNs)}: following~\cite{vsfa}, the CNNs are frozen, the features are cached, and the temporal module is trained for 2,000 epochs; the epoch with the highest validation SROCC gives the frozen-backbone model $M_0$. \emph{Step~2 (CNN adaptation without the temporal module)}: every training frame is labeled with the normalized score of its video, which provides $T$ times as many samples as videos. A linear head is fitted to these labels by ridge regression on the frozen features, and $\Theta(n)$ and the head are fine-tuned for five epochs with the frame-level L1 loss (Adam, learning rate $10^{-4}$); the head serves only this step. \emph{Step~3 (temporal module, adapted CNNs)}: the features are re-extracted with the adapted CNNs, and the temporal module is re-trained exactly as in Step~1, giving $M_1$. The final model is
\begin{equation}
M^{*}=\arg\max_{M\in\{M_0,M_1\}}\mathrm{SROCC}_{\mathrm{val}}(M).
\end{equation}
Both candidates are the best of 2,000 epochs, so the comparison is not biased toward a model already selected on the validation set; because the temporal module is re-trained, the CNNs can also use a larger learning rate than joint fine-tuning tolerates. The test set is never used for selection. The guard makes adaptation a safe default: when the adapted features do not generalize to the validation videos, the model falls back to the frozen CNNs.

\section{Experiments}\label{sec:exp}
\subsection{Setup}
We use \dbl{KoNViD-1k (1,200 videos)~\cite{konvid}}{CVD2014 (234)~\cite{cvd}}{LIVE-Qualcomm (208)~\cite{liveq}}{LIVE-VQC (585)~\cite{livevqc}}, which cover in-the-wild user-generated content and the capture distortions of consumer cameras, including smartphones. Each database is divided into 60\% training, 20\% validation, and 20\% test videos over ten random splits (those released with~\cite{vsfa}\ifincV, except for LIVE-VQC, whose splits are seeded\fi). Each video is represented by $T=32$ uniformly sampled frames at the original resolution. We report the mean SROCC and the Pearson linear correlation coefficient (PLCC) \DN{on the test videos} after a four-parameter logistic mapping. VSFA$^\dagger$ denotes VSFA re-trained by us with the same frames and splits, so that configurations A, E, C, and D share the temporal module and the protocol and differ only in the CNNs.

\subsection{Comparison and Ablation}
Table~\ref{tab:main} compares the configurations\ifDall\else; the proposed model D is evaluated on \ifDeq the first \nDK\ splits\else \nDK, \nDC, \nDL, and \nDV\ splits of KoNViD-1k, CVD2014, LIVE-Qualcomm, and LIVE-VQC, respectively\fi\fi. Three findings stand out. \emph{The proposed model improves the baseline on every database.} With the identical temporal module, D raises the SROCC of VSFA$^\dagger$ by \dbl{\aDAK}{\aDAC}{\aDAL}{\aDAV}\ on the \nword\ndb\ databases (\DN{\dbl{\pv\pvK}{\pv\pvC}{\pv\pvL}{\pv\pvV}, respectively, in paired $t$-tests over the \ifDall ten\else common\fi\ splits}), so the gain is due entirely to the frame features. \emph{The two pre-trainings are complementary.} No single pre-training is best everywhere: a single KonIQ-10k CNN (E) is the strongest frozen backbone on KoNViD-1k\ifincV\ and LIVE-VQC\fi\ifincL\ but falls below VSFA$^\dagger$ on LIVE-Qualcomm, whereas the dual CNN (C) is the only frozen configuration that improves on VSFA$^\dagger$ on all \nword\ndb\ databases\else, whereas the dual CNN (C) is the strongest on CVD2014 and improves on VSFA$^\dagger$ on all \nword\ndb\ databases\fi. For a device that meets arbitrary content, this consistency matters more than the best score on a single database. \emph{The effect of adaptation depends on the database.} The trainable-range control raises the SROCC by \aDCK\ on KoNViD-1k and by \aDCC\ on CVD2014. On LIVE-Qualcomm and LIVE-VQC, the validation guard keeps the model at the level of the frozen dual CNN, within \aDCL\ SROCC. The gain is largest on KoNViD-1k, which has the most training videos, but it does not follow the database size elsewhere, since LIVE-VQC has more training videos than CVD2014. \DN{Since later CNN layers encode increasingly task-specific features~\cite{yosinski}, the depth to adapt likely differs between databases.} \DN{Table~\ref{tab:range} varies the trainable range on KoNViD-1k. With all 48 layers, the guard keeps the frozen CNNs on eight splits and the SROCC at 0.798 over all ten splits.} The re-trained VSFA$^\dagger$ is lower than the values reported in~\cite{vsfa} on CVD2014 but higher on KoNViD-1k\ifincL\ and LIVE-Qualcomm\fi. We attribute these differences to the frame sampling (all frames in~\cite{vsfa}, 32 here) and to run-to-run variation such as random seeds and non-deterministic GPU computation; all comparisons are therefore made against VSFA$^\dagger$, which shares the protocol of the other rows.

\begin{table}[t]
\centering
\caption{\DN{Effect of the trainable range $n$ of the dual ResNet-50 on \textup{KoNViD-1k} (mean over the ten test sets). Params: trainable parameters per CNN.}}
\label{tab:range}
\setlength{\tabcolsep}{3pt}
\footnotesize
\begin{tabular}{lcccc}
\toprule
\DN{$n$ (layers)} & Fine-tuned layers & Params & SROCC & PLCC \\
\midrule
0 (C) & none & 0 & 0.803 & 0.809 \\
3 & last block \DN{of conv5\_x} & 4.5\,M & 0.815 & 0.822 \\
9 (D) & \DN{all blocks of conv5\_x} & 15.0\,M & 0.840 & 0.839 \\
18 & \DN{\begin{tabular}[c]{@{}c@{}}last 3 blocks of conv4\_x,\\ all blocks of conv5\_x\end{tabular}} & 18.3\,M & 0.839 & 0.837 \\
48 & all layers & 23.5\,M & 0.798 & 0.803 \\
\bottomrule
\end{tabular}
\end{table}

\subsection{Mobile-Friendly Backbone}
\DN{For consumer devices, we use the resource-efficient MobileNetV3-Large~\cite{mobilenetv3} as the backbone of the two CNNs, and $n=9$ is selected for fine-tuning.} As Table~\ref{tab:light} shows, one MobileNetV3 requires 2.2~GMACs per 960$\times$540 frame, one-nineteenth of a ResNet-50 (42.5~GMACs). Therefore, the dual MobileNetV3 (4.4~GMACs, 5.9\,M parameters) costs about one-tenth of the single-ResNet-50 (VSFA~\cite{vsfa}). \DN{Over the ten splits of KoNViD-1k, the lightweight MobileNetV3-Large backbone shows the same trend as ResNet-50. The proposed model D reaches 0.818, above the single ImageNet CNN (0.781), the single KonIQ-10k CNN (0.805), and the frozen dual CNN (0.805). \DN{Of the ten splits, D scores higher than the single ImageNet CNN on all ten, the single KonIQ-10k CNN on nine, and the frozen dual CNN on eight. The corresponding paired $t$-tests give $p<0.001$, $p=0.005$, and $p=0.001$.}}

\section{Conclusion}
This paper showed that lightweight NR-VQA for consumer devices can be made more accurate at the feature extraction stage alone. We proposed dual heterogeneous pre-training, in which CNNs pre-trained on different databases supply complementary semantic and distortion-aware features. We also proposed trainable-range control, which fine-tunes the last $n$ layers of each CNN at no inference cost and adopts them only when the validation performance improves. The backbone, the number of CNNs and their pre-training databases, and the trainable range $n$ are configurable~\cite{patent}. With ResNet-50, the proposed model improves the SROCC over the single-ResNet-50 model~\cite{vsfa} on all four databases, especially from \SAK\ to \SDK\ on KoNViD-1k. With MobileNetV3-Large, it needs only 4.4~GMACs per 960$\times$540 frame and still reaches \MD\ on KoNViD-1k, competitive with single ResNet-50 models at 42.5~GMACs (\SAK\ with ImageNet and \SEK\ with KonIQ-10k). Smartphones and streaming devices can thus manage the QoE without uploading user video. Both techniques act only on the CNN feature extractor and can also serve other regression tasks built on lightweight CNNs. Future work will examine how the trainable range varies across databases and measure on-device latency and energy.


\begin{thebibliography}{99}
\bibitem{iceic24} S. Hong, ``Trade-off experiments in efficient blind video quality assessment: An analysis on sampling strategies across CPU and GPU,'' in \emph{Proc. ICEIC}, 2024.
\bibitem{fastvqa} H. Wu \emph{et al.}, ``FAST-VQA: Efficient end-to-end video quality assessment with fragment sampling,'' in \emph{Proc. ECCV}, 2022, pp. 538--554.
\bibitem{dover} H. Wu \emph{et al.}, ``Exploring video quality assessment on user generated contents from aesthetic and technical perspectives,'' in \emph{Proc. IEEE/CVF ICCV}, 2023, pp. 20087--20097.
\bibitem{patchvq} Z. Ying, M. Mandal, D. Ghadiyaram, and A. C. Bovik, ``Patch-VQ: `Patching up' the video quality problem,'' in \emph{Proc. IEEE/CVF CVPR}, 2021, pp. 14014--14024.
\bibitem{mobilevit} S. Mehta and M. Rastegari, ``MobileViT: Light-weight, general-purpose, and mobile-friendly vision transformer,'' in \emph{Proc. ICLR}, 2022.
\bibitem{mobilenetv3} A. Howard \emph{et al.}, ``Searching for MobileNetV3,'' in \emph{Proc. IEEE/CVF ICCV}, 2019, pp. 1314--1324.
\bibitem{vsfa} D. Li, T. Jiang, and M. Jiang, ``Quality assessment of in-the-wild videos,'' in \emph{Proc. ACM Int. Conf. Multimedia}, 2019, pp. 2351--2359.
\bibitem{mdtvsfa} D. Li, T. Jiang, and M. Jiang, ``Unified quality assessment of in-the-wild videos with mixed datasets training,'' \emph{Int. J. Comput. Vis.}, vol. 129, no. 4, pp. 1238--1257, 2021.
\bibitem{imagenet} J. Deng, W. Dong, R. Socher, L.-J. Li, K. Li, and L. Fei-Fei, ``ImageNet: A large-scale hierarchical image database,'' in \emph{Proc. IEEE CVPR}, 2009, pp. 248--255.
\bibitem{konvid} V. Hosu \emph{et al.}, ``The Konstanz natural video database (KoNViD-1k),'' in \emph{Proc. QoMEX}, 2017, pp. 1--6.
\bibitem{cvd} M. Nuutinen, T. Virtanen, M. Vaahteranoksa, T. Vuori, P. Oittinen, and J. H\"akkinen, ``CVD2014---A database for evaluating no-reference video quality assessment algorithms,'' \emph{IEEE Trans. Image Process.}, vol. 25, no. 7, pp. 3073--3086, 2016.
\bibitem{liveq} D. Ghadiyaram, J. Pan, A. C. Bovik, A. K. Moorthy, P. Panda, and K.-C. Yang, ``In-capture mobile video distortions: A study of subjective behavior and objective algorithms,'' \emph{IEEE Trans. Circuits Syst. Video Technol.}, vol. 28, no. 9, pp. 2061--2077, 2018.
\bibitem{livevqc} Z. Sinno and A. C. Bovik, ``Large-scale study of perceptual video quality,'' \emph{IEEE Trans. Image Process.}, vol. 28, no. 2, pp. 612--627, 2019.
\bibitem{koniq} V. Hosu, H. Lin, T. Sziranyi, and D. Saupe, ``KonIQ-10k: An ecologically valid database for deep learning of blind image quality assessment,'' \emph{IEEE Trans. Image Process.}, vol. 29, pp. 4041--4056, 2020.
\bibitem{yosinski} J. Yosinski, J. Clune, Y. Bengio, and H. Lipson, ``How transferable are features in deep neural networks?'' in \emph{Proc. NeurIPS}, 2014, pp. 3320--3328.
\bibitem{bvqa} B. Li, W. Zhang, M. Tian, G. Zhai, and X. Wang, ``Blindly assess quality of in-the-wild videos via quality-aware pre-training and motion perception,'' \emph{IEEE Trans. Circuits Syst. Video Technol.}, vol. 32, no. 9, pp. 5944--5958, 2022.
\bibitem{simplevqa} W. Sun, X. Min, W. Lu, and G. Zhai, ``A deep learning based no-reference quality assessment model for UGC videos,'' in \emph{Proc. ACM Int. Conf. Multimedia}, 2022, pp. 856--865.
\bibitem{ptmvqa} K. Yuan \emph{et al.}, ``PTM-VQA: Efficient video quality assessment leveraging diverse pretrained models from the wild,'' in \emph{Proc. IEEE/CVF CVPR}, 2024, pp. 2835--2845.
\bibitem{patent} \DN{Y. S. Kwak and S. M. Hong}, ``Method for evaluating video quality based on non-reference video,'' \DN{U.S. Patent 12\,524\,860, Jan. 13, 2026}.
\end{thebibliography}
\end{document}